\documentclass{CUP-JNL-DAP}

\usepackage[T1]{fontenc}
\usepackage[utf8]{inputenc}
\usepackage{graphicx}
\usepackage{amsmath}
\usepackage{newtxtext}
\usepackage{newtxmath}
\usepackage{textcomp}
\usepackage{tabularx}
\usepackage{array}
\usepackage{xcolor}
\usepackage[authoryear,round]{natbib}
\usepackage{hyperref}

\newcolumntype{L}{>{\raggedright\arraybackslash}X}
\setcitestyle{aysep={}}
\articletype{RESEARCH ARTICLE}
\jname{Preprint}
\jyear{2026}
\copytext{}
\makeatletter
\def\printhistory{\par\vskip4pt}
\def\ps@titlepage{\def\@oddhead{\opheaderfont\textit{Preprint}\hfill}\let\@evenhead\@oddhead
  \def\@oddfoot{}\let\@evenfoot\@oddfoot}
\makeatother
\begin{document}

\begin{Frontmatter}

\title[Accuracy can be uninformative]{Accuracy can be uninformative: a case study of data provenance in machine-learning credit scoring}

\author[1]{Daniel Nathan Tatchou Nkouindja}
\author*[2,3]{Jean Louis Ebongue Kedieng Fendji}\email{jl.fendji@egcim-univ-ndere.cm}\orcid{0000-0001-9803-6981}
\author[4]{Christopher Thron}
\author[5]{Marcellin Atemkeng}

\authormark{Daniel Nathan Tatchou Nkouindja \etal}

\address[1]{\orgdiv{Department of Mathematics and Computer Science, Faculty of Science}, \orgname{University of Ngaoundere}, \orgaddress{\city{Ngaoundere}, \postcode{454}, \country{Cameroon}}}
\address*[2]{\orgdiv{Centre for Research, Experimentation, and Production, School of Chemical Engineering and Mineral Industries}, \orgname{University of Ngaoundere}, \orgaddress{\city{Ngaoundere}, \postcode{454}, \country{Cameroon}}}
\address[3]{\orgname{Stellenbosch Institute for Advanced Study (STIAS), Wallenberg Research Centre, Stellenbosch University}, \orgaddress{\street{10 Marais Road}, \city{Stellenbosch}, \postcode{7600}, \country{South Africa}}}
\address[4]{\orgdiv{Department of Science and Mathematics}, \orgname{Texas A\&M University-Central Texas}, \orgaddress{\city{Killeen}, \postcode{76549}, \country{USA}}}
\address[5]{\orgdiv{Department of Mathematics}, \orgname{Rhodes University}, \orgaddress{\city{Grahamstown}, \postcode{6140}, \country{South Africa}}}


\abstract{Machine learning has been proposed for the credit scoring of borrowers without conventional records, and studies typically report high accuracy as evidence that it works. In a case study of smallholder farmers in Cameroon, we show that such a figure says little when data provenance is unknown. We analyse 89 matured agricultural loans of a microfinance institution, transcribed after the outcomes were known. With all transcribed fields, five standard classifiers reach areas under the ROC curve (AUC) between 0.94 and 0.98. We then exclude five undated judgements of the loan officer and an account record that appears to contain the loan itself. On the 16 distinct fields that remain, the AUC lies between 0.80 and 0.87, and a rule with two conditions reaches 0.82. Four findings do not depend on when the fields were written. First, the removal of any single judgement leaves the AUC at 0.95 or more, whereas the removal of all five lowers it to 0.80, so the usual robustness check misses this dependence. Second, two simple checks, for identical fields and against a simple rule, reveal it. Third, withholding sex does not neutralise the model, because correlated fields carry the difference. Fourth, records whose outcome was still open at transcription form a control group for entries written after the fact. The data also lack refused applications, repayment dates and the lending scale, and each omission blocks a particular lending decision. We derive a specification of the records that each decision requires, to be completed before extraction.}

\begin{policy}
Lenders, regulators and funders are increasingly told that machine-learning credit scores can replace the financial records that smallholder farmers lack. This study shows that high accuracy alone is not sufficient evidence for that claim. Standard models separated defaulted from repaid loans almost perfectly at a Cameroonian microfinance institution. This result rested on loan officer judgements that could not be shown to precede the lending decision, and one account record appeared to contain the loan itself. Without these fields, every model performed markedly worse. Refused applications, repayment histories and the lending scale were not collected. The paper specifies the records that a loan database needs to support loan approval, monitoring or sizing. Most of these records exist in lenders' paper files.
\end{policy}

\end{Frontmatter}

\section{Introduction}\label{sec:intro}

Access to credit is limited for smallholder farmers. In Cameroon, access to banking services reached only 33.1 per cent of the population in 2022 \citep{kouam2024}. Among maize growers in the Northwest Region, access to agricultural credit significantly raises yields once selection into borrowing is accounted for, yet uptake remains low \citep{khan2025}. Across sub-Saharan Africa and Southeast Asia, an estimated demand of USD~160 billion for agricultural enterprise finance meets a formal supply of roughly USD~54 billion \citep{isf2022}, and lending based on collateral has not closed this gap \citep{adesina2014}. Microfinance institutions were designed to lend without collateral or credit histories \citep{armendariz2005}. In Cameroon they form a regulated sector of several hundred licensed institutions \citep{kouam2024}.

Machine learning has been proposed as a means of assessing borrowers who lack conventional records. A review documents a substantial literature on digital credit scoring in rural finance \citep{kumar2021}. Ensemble classifiers have been reported to sort microcredit borrowers into three credit categories with an accuracy of around 80 per cent \citep{ampountolas2021}, and supervised methods have been reported to improve the assessment of informal merchants \citep{kazimoto2025}. Performance figures of this kind are generally presented as evidence that an algorithm can substitute for the records that these lenders lack. In this paper the term accuracy is used in a broad sense for any summary measure of predictive performance. Our own main measure is the area under the ROC curve (AUC).

The interpretation of such a figure depends on the data from which it was computed. A performance measure summarises how well the outcome can be separated in one particular set of records. Its meaning for a lending decision depends on when each field was recorded, on which applicants are absent from the records, on whether the fields measure what their names indicate, and on whether the records contain the quantities on which the decision depends. We call provenance the information on when each field was written, by whom and from which form, and on whether two fields record the same thing. One known difficulty is class imbalance. A Cameroonian study of bank loans to individuals reports a correct classification rate of 90.8 per cent on 448,364 validation files \citep{ayoubene2026}. According to the counts given in that study, only about 3 per cent of the files are in default, so a rule that predicts repayment for every file would score about 97 per cent. The AUC values reported in the same study, which are not affected by imbalance, range from 0.78 to 0.89. The difficulty examined in the present paper is of a different kind. Our main measure is the AUC, our sample is nearly balanced, and the result still cannot be used to support lending decisions, because the data do not contain the information needed to interpret it.

We study 100 loan files opened in 2023 by a Cameroonian microfinance institution that lends to growers of maize and tomatoes. Of these loans, 89 had reached a final outcome when the data were collected. Data leakage is the main methodological concern in this literature \citep{kapoor2023}. We therefore fitted five classifiers under repeated cross-validation, with all preprocessing and all tuning carried out within the training data. With all transcribed fields, the classifiers reach AUC values between 0.94 and 0.98, and two simple conditions perform equally well. All 45 borrowers whose previous loan was appraised as being in arrears defaulted, and none of the 19 borrowers who grew a crop other than maize defaulted. The appraisal of the previous loan, however, is a judgement of the loan officer that carries no date, and the spreadsheet was completed after the outcomes were known. We therefore exclude it, together with the four other judgements of the officer. We also exclude the account turnover of the past 12 months, because its values are those expected if it contains the disbursement and the repayment of the loan itself (Section~\ref{sec:readings}). On the 16 distinct fields that remain, the five classifiers reach AUC values between 0.80 and 0.87, close to the 0.82 of a rule with two conditions.

The database does not allow these results to be interpreted, for three reasons. First, no field carries a date. The appraisal of the previous loan may have been recorded before the lending decision. In that case it is a usable predictor, and the institution approved 45 applicants whose repayment record it had already judged to be poor. The appraisal may also have been recorded after the outcome of the current loan was known. In that case it restates the outcome, and the high accuracy is an artefact of the way in which the files were transcribed. The account turnover raises the same difficulty. Second, three pairs of fields with different names hold identical values in every file, and the judgements most strongly associated with default are highly correlated with one another. As a result, the removal of any single judgement leaves the performance unchanged, and this standard check does not reveal the origin of the result. Third, the database contains no refused applications, no repayment dates, no identifier of the credit product and no record of the internal scale that sets loan ceilings. Each of these omissions prevents the use of a scoring model for one of three lending decisions, which are approval, monitoring and loan sizing.

Two clarifications are necessary. The first concerns the role of the analysis. The exclusion of data leakage from the analysis pipeline serves as a control, since it shows that the difficulty does not arise from the choices made in the analysis. The second concerns causation. The omissions explain why the result cannot be interpreted or used. With one exception, they do not explain why the AUC is high. The absence of refused applications, of dates and of the lending scale has no effect on the AUC, and duplicated fields obscure the origin of the result without increasing it. The exception is that the judgements of the officer and the account turnover may contain the outcome. The internal evidence points in this direction, but only the paper files can confirm it (Section~\ref{sec:readings}).

The omissions arise from the way in which the data were extracted and not from the record keeping of the institution. Refused applications are archived on paper at the branches, repayment incidents are dated in the reports of field visits, the repayment schedule is held in the accounting software, and the scale that sets credit ceilings is a standing internal document. None of these records was extracted, because the extraction was not designed around a lending decision. The data were assembled for an earlier modelling exercise, through a student placement held by one of the authors (Section~\ref{sec:assembly}). The present paper therefore examines a practice in which the authors themselves took part.

The paper makes three contributions.
\begin{enumerate}
  \item It specifies the records that a credit scoring database must contain for each of three lending decisions, and it identifies the records without which a decision cannot be supported.
  \item It presents a case in which each omission from the database leaves a nearly perfect AUC impossible to interpret or to use, although the analysis passes the standard checks for data leakage. It also shows how much of that AUC depends on fields that cannot be dated.
  \item It describes two checks that can be carried out before modelling at little cost, and one method for detecting entries written after the fact. The first check verifies that no two fields are identical. The second compares the model with the best rule based on one or two conditions. The method uses the records whose outcome was still open at transcription as a control group. All three are released as functions that can be applied to any table.
\end{enumerate}

The conclusions are limited to this case. One institution, 89 files and the account of one practitioner do not support general statements about microfinance in Cameroon or about agricultural lending in Africa. The specification is proposed for testing and has not been validated.

The paper is organised as follows. Section~\ref{sec:related} reviews related work. Section~\ref{sec:setting} describes the institution, the lending process and the data. Section~\ref{sec:methods} presents the methods and Section~\ref{sec:findings} the results. Section~\ref{sec:lacked} examines the omissions in the database and their consequences. Section~\ref{sec:framework} sets out the resulting data requirements, Section~\ref{sec:implications} discusses their implications, Section~\ref{sec:limitations} states the limitations of the study and Section~\ref{sec:conclusion} concludes.

\section{Related work}\label{sec:related}

The work reviewed in this section addresses the analysis, the evaluation and the documentation of data. Each strand makes an assumption about what the database already contains, and the review is organised around these assumptions. Supplementary Table~S1 relates each strand to the stage of a scoring project that it addresses.

\subsection{Machine learning for credit scoring in low income settings}

Applications of machine learning to credit now extend from the assessment of borrowers to the prediction of the failure of microfinance institutions \citep{garcialopez2025}. They have been criticised on the ground that methods requiring large amounts of data transfer poorly to settings where data are scarce and costly \citep{katende2026}. These studies generally assume that the database is adequate for the decision that the model is intended to support. They seldom report what happened to refused applications, or where, when and by whom each variable was recorded. The Cameroonian study cited above identifies its source, which is a national database of loans granted to individuals, and its sampling method. It does not report on refusals or on the way in which each field was recorded \citep{ayoubene2026}. We take no position on the merits of that study. Our concern is that current reporting conventions treat this information as optional.

\subsection{Data leakage and selective labels}

\citet{kapoor2023} identify eight forms of data leakage that affect 329 papers in 17 fields. Most of these forms arise in the analysis pipeline and can be corrected by changing the analysis. Two arise in the data. The first is the use of features that would not legitimately be available when the prediction is made. The second is the use of test data drawn from a population other than the population of interest. Both may be present in our case, since a field may have been recorded after the outcome was known and the sample contains approved loans only. Neither problem can be detected by restricting preprocessing to the training data. The usual robustness check is also ineffective, because measures of importance obtained by removing a field and refitting the model are unreliable when other fields carry the same information \citep{strobl2008,hooker2021}.

Lending data record outcomes only for accepted applicants. \citet{lakkaraju2017} formalise this as the selective labels problem. \citet{kozodoi2025} evaluate strategies of reject inference against data from a randomised trial. They conclude that these strategies yield modest gains and that the correction of sampling bias at the evaluation stage is more promising. Both studies treat refused applicants as unobserved. We add that some information on this population can be obtained at the collection stage when the lender keeps the files of refused applicants, as the institution studied here does.

\subsection{Credit rationing and loan terms}

\citet{stiglitz1981} showed that, under imperfect information, lenders ration credit by quantity and refuse some applicants who appear identical to those they accept. In the institution studied here, the account of the loan officer suggests that a weak application is more often completed or adjusted than refused. Amounts are set against a standing scale, and a doubtful project may be accepted on the strength of a security that is easy to realise. Rationing would then appear in the terms of the loans that are granted more than in the population of refused applicants. The effect of loan size on repayment is a causal question. Recent work estimates the effects of continuous loan treatments with several dimensions under monotonicity constraints \citep{zhao2025}. Such methods require variation in loan terms and a record of how the terms were set. Section~\ref{sec:terms} shows that our database contains neither.

\subsection{Documentation and specification of data}

Datasheets \citep{gebru2021}, Data Cards \citep{pushkarna2022} and Model Cards \citep{mitchell2019} are frameworks for the documentation of datasets and models, and the TRIPOD statement specifies what a prediction study must report \citep{collins2015}. These frameworks ask about provenance, the timing of collection, sampling, missing data, subgroups and consent. They assume that a dataset already exists and can be described by a person who is able to answer for it. They specify what should be disclosed about a database. They do not specify what a database must contain in order to support a particular decision.

Two lines of work address the stage before collection. \citet{jo2020} draw on archival practice and argue for an explicit collection policy, in which appraisal records preserve the reasons for exclusion. \citet{hutchinson2021} adapt requirements specification from software engineering and ask the producers of data to declare the intended uses and the instances, features and distributions that are required. A template of this kind must serve every domain and therefore cannot name the variables that a given task needs. The database examined here could have satisfied such a template, since a generic template does not require that refused files be digitised or that an appraisal be dated.

The present paper supplies the content of such a specification for one type of lender and three lending decisions. It differs from the general frameworks in four respects. It states which records each decision requires and which of them are indispensable. It is intended to be completed before extraction. It names entries that are specific to lending, such as refused applications, the lending scale, an identifier of the credit product, and a label stating whether each field is a fact or a judgement. Finally, it combines the documentation of provenance with a check that no two fields record the same information. This approach is consistent with the established view that data quality is a relation between a dataset and a task and is not a property of the dataset alone \citep{wang1996}.

\subsection{Classification and data practices}

A further body of work studies how records and classification systems shape the objects that they describe \citep{bowker1999}. Credit scoring sorts populations into categories that affect access to resources \citep{fourcade2013}, and important commitments are made when a business concern is translated into a learning problem \citep{passi2019}. Data problems in applications of artificial intelligence often originate in practices that precede the analysis, and their effects accumulate in later stages \citep{sambasivan2021}. An ethnographic study of digital lending in Kenya shows that scoring depends on the continual work of practitioners \citep{mwesigwa2026}. Other authors caution against the assessment of data practices in the global South by standards imported from elsewhere \citep{milan2019,couldry2019,valente2024,nmi2025}. In view of this literature, we describe the process of the institution before evaluating the data, and we do not generalise beyond the case.

\section{Setting and data}\label{sec:setting}

The database analysed in this paper is the product of an approval process with five decision stages. This section describes the institution, the way in which the data were assembled, the lending process, and the records that the process generates.

\subsection{The institution and the sample}\label{sec:sample}

The data come from one microfinance institution of the second category under the banking regulation of the Central African Economic and Monetary Community (CEMAC). An institution of this category is a joint stock company licensed to collect savings from the public and to lend to third parties, in contrast to mutual societies, which serve their members \citep{kouam2024}. It lends to individual customers and does not use group liability \citep{armendariz2005}. The loans were granted in 2023 by two branches in the western highlands, mainly to growers of maize and tomatoes. The institution and its branches are not named, and no record of an individual borrower is reproduced.

The 100 files form a convenience sample assembled from branch records without a probabilistic design. The default rate of the whole portfolio of the institution is unknown to us. The default rate of 55 per cent in the sample therefore cannot be taken as an estimate of portfolio risk. Table~\ref{tab:descriptives} describes the 89 matured loans.

\begin{table}[t]
\TBL{\caption{Descriptive statistics for the analytical sample of 89 matured loans (amounts in FCFA). Maxima are withheld because an extreme value could identify a borrower. Age is missing for one file. Of the 89 loans, 49 (55 per cent) ended in default.}\label{tab:descriptives}}
{\fontsize{9}{11}\selectfont\setlength{\tabcolsep}{6pt}%
\centering
\begin{tabular}{lrrrr}
\toprule
Variable & $n$ & Median & Mean & Mean/median \\
\midrule
Age (years) & 88 & 41 & 41.6 & 1.0 \\
Years in the activity & 89 & 4 & 5.3 & 1.3 \\
Cultivated area (ha) & 89 & 1.0 & 1.75 & 1.8 \\
Recorded loan term (months) & 89 & 1 & 2.45 & 2.5 \\
Requested loan amount & 89 & 350,000 & 1,296,404 & 3.7 \\
Account turnover, past 12 months & 89 & 700,000 & 10,183,318 & 14.5 \\
Declared income & 19 & 5,400,000 & 15,511,737 & 2.9 \\
Debt ratio & 19 & 0.65 & 0.62 & 1.0 \\
\botrule
\end{tabular}\par}
\end{table}

Three features of the sample should be noted. First, the monetary variables are strongly skewed to the right. Second, the declared income and the debt ratio are available for only 19 files. The declared income is not an income from outside the farm. It is the estimate of crop revenue that the loan officer makes during the appraisal (Section~\ref{sec:records}). The 19 files with a declared income are exactly the 19 files for a crop other than maize, and none of these loans ended in default. We do not know why the estimate was recorded for these files only. A form specific to the crop, a difference in practice between the two branches and a habit of transcription are all possible explanations.

Third, the recorded loan term is one month for 50 of the 89 files and four or five months for 27. The growing cycle of a maize variety cultivated in the western highlands is 110 to 130 days \citep{tsafack2024}, so a term of one month cannot cover a crop cycle. The files with a term of one month differ in other respects. In 38 of these 50 files the borrower is recorded as not having cultivated during the three preceding seasons, and the default rate is 0.76 compared with 0.28 for the other files. The most plausible interpretation is that the sample combines at least two credit products, which are seasonal crop finance and shorter credit for working capital or trading. No field identifies the product, and the loan term is the only available proxy (Section~\ref{sec:product}).

\subsection{Assembly of the data}\label{sec:assembly}

The data were not exported from a management information system. Access was obtained through a student placement in the commitments department of the head office, held by one of the authors. Loan officers at the two branches transcribed information from the paper files into a spreadsheet that had been designed for an earlier modelling exercise. The transcription took place after 89 of the 100 loans had reached a final outcome. Each variable therefore results from two selections. The first is the selection of what the institution recorded during the approval process. The second is the selection of what was later transcribed.

To document the first selection, a senior loan officer answered five open questions in writing in August 2026. The questions concerned the constitution of a file, the approval process, the mitigation of risk, the assessment of repayment capacity in the absence of formal income, and the definition of default. This material describes the process. It does not support sociological inference. The officer gave written consent to participation and to the publication of the passages reported here.

\subsection{The lending process}\label{sec:process}

\begin{figure}[!tp]
\FIG{\includegraphics[width=0.8\textwidth]{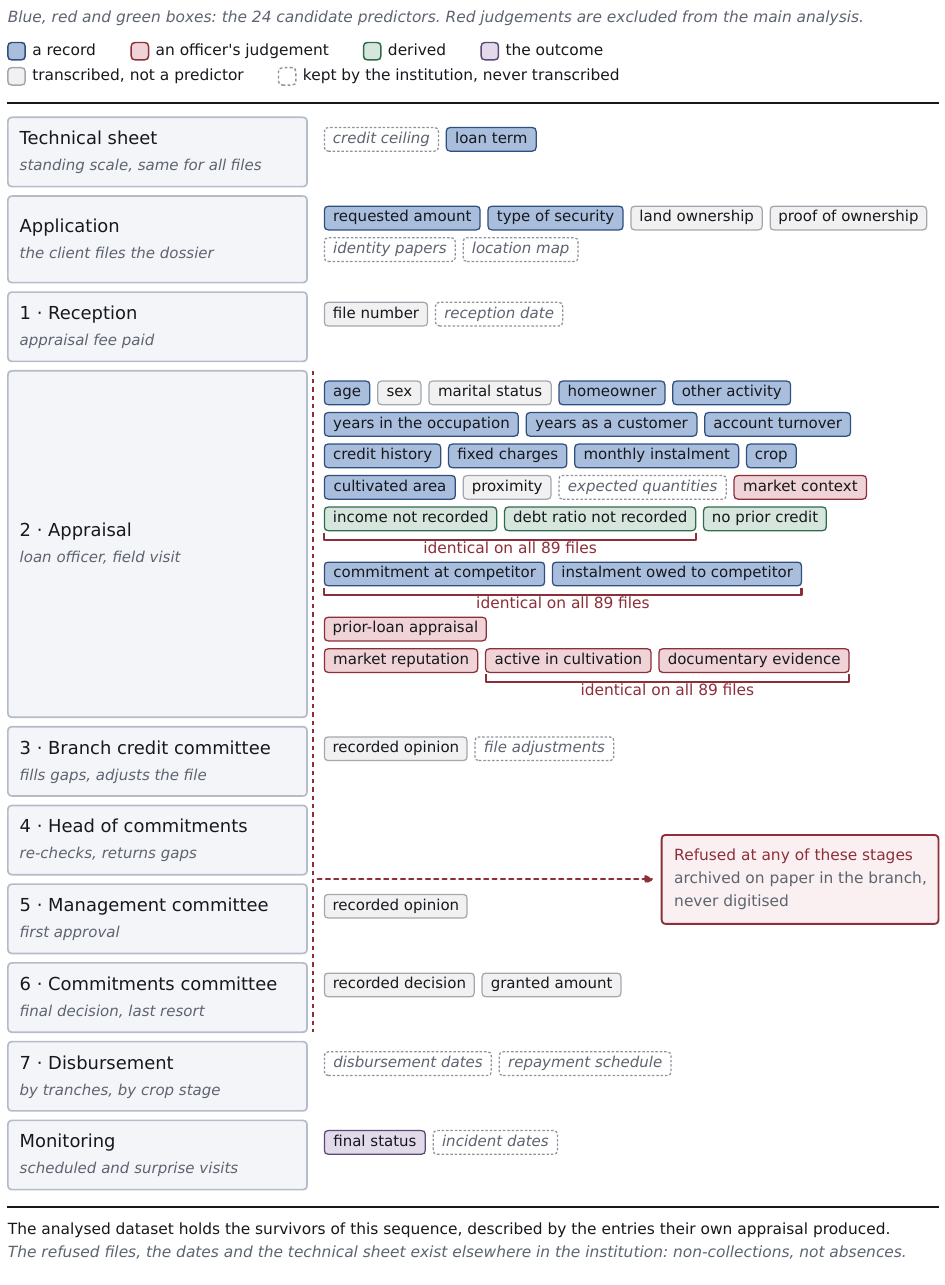}}
{\caption{The lending process and the stage at which each of the 34 transcribed fields is produced. The blue, red and green boxes are the 24 candidate predictors. Blue boxes are records, red boxes are judgements of the loan officer, and green boxes are indicators derived by the authors. The purple box is the outcome. Light grey boxes with a solid outline are fields that were transcribed but not used as predictors. Boxes with a dashed outline are records that the institution keeps but that were not transcribed. Brackets mark the three pairs of fields that are identical in all 89 files (Section~\ref{sec:identical}). The classification of fields as records or judgements is ours. Supplementary Table~S2 lists the predictors}\label{fig:cascade}}
\end{figure}

An application consists of a handwritten request, an identity card, a taxpayer number, a location sketch, evidence of rights over the land, and a security, which is either a deed of sale of land or a personal guarantee. After payment of an appraisal fee, a loan officer visits the farm and the home of the applicant, enquires about the standing of the applicant in the neighbourhood, and prepares an appraisal sheet. The file then passes through four further levels, which are the branch credit committee, the head of commitments, the management committee and the commitments committee. The last of these takes the final decision. Including the appraisal by the officer, an application can therefore be stopped at five stages (Figure~\ref{fig:cascade}).

Two features of this process affect the interpretation of the data. First, the intermediate committees do not only accept or refuse. They also return files for completion. In the words of the officer, the branch committee ``fills the gaps''. An application that would fail in its initial form can therefore be modified until it is accepted, which reduces the number of outright refusals. Second, refusals are not homogeneous. A refusal at the branch and a refusal by the final committee carry different information.

\subsection{Records produced by the process}\label{sec:records}

The approval process relies on two documents. The technical sheet is a standing internal scale. For each crop, it sets a credit ceiling and a loan duration as a function of the area farmed. The appraisal sheet records what the officer observed and judged about one applicant. Because the ceiling is set by the scale, a granted amount lower than the requested amount is not in itself evidence that the applicant was considered risky. The discretion of the lender lies in departures from the scale. These cannot be measured without the technical sheet, which was not transcribed.

The appraisal sheet contains the estimate of repayment capacity, which is calculated from the crop, the area, the expected harvest in bags and current prices. The income variable in Table~\ref{tab:descriptives} is this estimate and not a measured income. The sheet also contains a field labelled \emph{moralit\'e}, which we translate as market reputation. According to the officer, it combines four elements, which are experience, an enquiry in the neighbourhood, the quality of past repayment and cooperativeness during the appraisal. Two of these elements are matters of record and two are judgements, and the database does not distinguish between them. This field is different from market context, an ordinal field that is intended to describe the state of the market for the crop.

The account turnover is labelled in French \emph{mouvements confi\'es sur les 12 derniers mois}, which means the movements entrusted to the institution over the last 12 months. This is a banking term. It denotes the total of the credits to the account that a customer holds at the institution, and it does not include debits. The database does not state from which date the 12 months are counted, or whether the value was taken from the accounting software or copied from the appraisal sheet.

The institution keeps several further records that were not transcribed. Refused applications are archived on paper at each branch. Loans are disbursed in tranches linked to crop stages. Repayment is monitored through scheduled and unannounced visits, and the visit reports give the date of each incident. The accounting software holds the repayment schedule. The credit product to which each file belongs is known to the officer who opened it. Section~\ref{sec:lacked} examines the consequences of these omissions. Following the rule applied by the institution, a loan is classified as in default when it has been in arrears for 90 days.

\section{Methods}\label{sec:methods}

The analysis was designed to exclude data leakage in the analysis pipeline, so that the result could serve as a control. If a result obtained under these conditions still cannot be interpreted, the reason must be sought in the data and not in the analysis. Full specifications are given in Supplementary Section~S2, and the released code reproduces the reported figures.

\subsection{Outcome and predictors}\label{sec:predictors}

Eleven of the 100 files concern loans that were still in progress. They were excluded from the main analysis and included in a sensitivity analysis. The analytical sample consists of 89 matured loans, of which 49 ended in default and 40 were repaid. The outcome is default on the current loan, as classified by the institution, and default is the positive class. Seven loans recorded as ``fully repaid with difficulty'' were coded as repaid. Alternative codings are reported in the supplement.

The transcription contains 34 fields, of which 24 were retained as candidate predictors (Figure~\ref{fig:cascade}). Ten fields were not used. Six of them are constant or nearly constant. The file number identifies the applicant. The granted amount is a result of the decision. Sex and marital status were reserved for a subgroup audit. A lending decision that depended on the sex or the marital status of the applicant would be discriminatory, and it is common practice in credit scoring to exclude such attributes from the model. They were retained in order to audit the predictions of the model. The default rate in the sample is higher for women (0.70, 19 of 27 loans) than for men (0.48, 30 of 62 loans). This difference is examined in Section~\ref{sec:sensitivity} and was not used for prediction.

Some preparation steps use neither the outcome nor any estimated quantity. They were applied once to the whole table. Spellings were harmonised, the cultivated area was extracted from text, and the appraisal of the previous loan and the market context were coded on ordinal scales. The declared income and the debt ratio, which are missing for 70 of the 89 files, were not used as predictors. They were replaced by two indicators of their absence (Supplementary Section~S7).

The appraisal of the previous loan, which is labelled prior-loan appraisal in Figure~\ref{fig:cascade} and, with its scale reversed, in Figure~\ref{fig:correlation}, describes the repayment of an earlier loan of the borrower. According to the design of the appraisal form, it is completed before the decision on the current application. Section~\ref{sec:readings} examines whether this was in fact the case.

Five of the 24 candidate predictors are judgements of the loan officer and not records. They are the appraisal of the previous loan, market reputation, activity in cultivation during the three preceding seasons, documentary evidence of activity, and market context. Market context is the personal judgement of the officer on the market conditions faced by the applicant. None of these fields is dated, and Section~\ref{sec:readings} explains why they may have been written once the outcome was known. They are excluded from the main analysis. In addition, three pairs of fields hold identical values in every file (Section~\ref{sec:identical}). Identical predictors add no information and should be removed before modelling, so one field of each pair was removed. One of the three pairs consists of judgements and is already excluded. Finally, the account turnover is excluded, because its values suggest that it contains the loan itself (Section~\ref{sec:readings}). The main analysis therefore uses 16 predictors, and we call them the 16 distinct fields. The AUC obtained when the account turnover is restored, and the AUC obtained with all 24 fields, are reported only as illustrations of what undated fields can produce.

\subsection{Models}\label{sec:models}

Five classifiers were compared with a baseline. The baseline uses no predictor and assigns to every loan the more frequent outcome, which is default. Three of the classifiers are logistic regressions with a penalty on the size of the coefficients. The first uses a ridge (L2) penalty of fixed strength ($C = 1$). The second uses a ridge penalty and the third a lasso (L1) penalty, and in both the strength of the penalty is tuned. The fourth classifier is a random forest of 300 trees, and the fifth is a support vector machine with a radial basis kernel. The random forest and the support vector machine use the default settings of scikit-learn 1.9. For the forest, these are trees of unlimited depth and a number of candidate features at each split equal to the square root of the number of features. For the support vector machine, they are $C = 1$ and a kernel width scaled to the data. A logistic regression without penalty is not reported, because with all fields the nearly complete separation of the two classes (Section~\ref{sec:univariate}) causes its coefficients to diverge.

The tuned ridge logistic regression is the reference model. After the categorical fields are coded as indicator variables, the 16 predictors occupy 25 columns. The reference model therefore estimates 26 parameters, which are 25 coefficients and an intercept. The smaller outcome class contains 40 loans, which corresponds to about 1.5 events per estimated parameter. With all 24 fields, the model estimates 37 parameters, or about 1.1 events per parameter. This is far below the ten events per variable of the conventional rule \citep{peduzzi1996} and below the sample sizes indicated by more recent criteria \citep{riley2019,vansmeden2019}. The penalty makes the model estimable in these conditions, but it does not remove the sampling error of a sample of 89 files.

A sample of this size is small for any of the five classifiers, and particularly for the random forest and the support vector machine. The number of trees is not the source of the difficulty, because additional trees stabilise the average prediction and do not increase overfitting. The difficulty is that trees of unlimited depth, like a flexible kernel, can fit a small sample very closely. We do not propose these two models for use. They are included only to test whether the result depends on the family of model. Because performance is always measured on files that were not used for fitting (Section~\ref{sec:evaluation}), a model that fits the training data too closely obtains a lower measured performance and not a higher one.

\subsection{Evaluation by cross-validation}\label{sec:evaluation}

Performance was estimated by stratified fivefold cross-validation repeated ten times. In one repetition, the 89 loans are divided at random into five groups, called folds, of 17 or 18 loans, with approximately the same proportion of defaults in each fold. Each fold is used once as the test set, and the model is fitted on the other four folds. Every loan thus receives one predicted probability of default from a model that was fitted without it. The procedure was repeated ten times with different random divisions. This gives 50 fitted models for each classifier and ten predicted probabilities for each loan. The ten probabilities of each loan were averaged, and each performance measure was computed once from the 89 averaged probabilities.

To prevent data leakage, every quantity estimated from data was computed on the training folds only and then applied to the test fold. This applies to the imputation of missing values, which uses the median for numerical fields and the most frequent value for categorical fields. It also applies to standardisation, to the coding of categorical fields as indicator variables, including the pooling of rare categories, and to the selection of variables. For the two tuned logistic regressions, the strength of the penalty was chosen by a second fivefold cross-validation carried out within each training set. This procedure is known as nested cross-validation.

Table~\ref{tab:performance} reports five measures. The AUC is the probability that a randomly chosen defaulted loan receives a higher predicted probability of default than a randomly chosen repaid loan. It equals 0.5 for a prediction that carries no information and 1 for a perfect ranking. The area under the precision and recall curve (PR AUC) summarises the ability of the model to identify defaults, and its value for a prediction without information equals the default rate. The Brier score is the mean squared difference between the predicted probability of default and the outcome, where the outcome is coded 1 for default and 0 for repayment. It equals 0 for perfect predictions, and lower values are better. Specificity and balanced accuracy are computed after each loan is classified as a default when its predicted probability is at least 0.5. Specificity is the proportion of repaid loans that are classified as repaid. Sensitivity is the proportion of defaulted loans that are classified as defaults. Balanced accuracy is the mean of specificity and sensitivity.

Confidence intervals were obtained by a percentile bootstrap with 1,000 resamples of the 89 averaged predictions. These intervals describe the variability of each measure within this sample. They do not include the variability that would result from fitting the models to a new sample, and they therefore understate the total uncertainty.

The classifiers are all evaluated on the same 89 loans, so their AUC values are correlated, and the overlap of their intervals does not show whether they differ. Two classifiers were therefore compared through the paired difference. The 89 loans were resampled once per bootstrap replicate, and the difference in AUC was recomputed within each of 2,000 replicates. The test of \citet{delong1988} was used as a check.

\subsection{Additional analyses}\label{sec:additional}

Four further analyses were carried out. First, the association of individual fields with default was examined through the default rate observed for each value of a field, through the AUC of the field used alone, and through the correlation of each field with the outcome and with the other fields. Second, the classifiers were compared with simple rules based on one or two conditions of the form ``field equals value''. Because the choice of the conditions is itself a form of fitting, the rule was also selected within each training set of the cross-validation and evaluated on the corresponding test fold. Third, the reference model was fitted again after the removal of fields, one at a time and in groups, and separately within subsets of the sample. Fourth, the sensitivity of the results to the coding of the outcome, to the inclusion of the loans in progress and to the size of the training sample was examined.

\subsection{Reproducibility, confidentiality and use of artificial intelligence}\label{sec:repro}

Random seeds were fixed for the estimators and for the resampling scheme. When only the resampling seed was fixed, the frequencies of selection by the lasso varied by up to eight percentage points between runs (Supplementary Section~S6). Automated checks in the code verify counts, recomputed sensitivity and the range of the probabilities. During the sensitivity analysis on the coding of the outcome, these checks detected a coding error that would otherwise have produced a plausible but incorrect result.

The borrower records are not shared. The code is released with a synthetic dataset, which is described in the Data availability statement.

The analysis code was written and refactored with Anthropic's Claude (Claude Opus 4.8, Claude Opus 5, Claude Opus 5.5 and Claude Opus 5.6, used through Claude Code between August and December 2026) under the direction of the authors. Three elements of the analysis were proposed by the model in response to questions from the authors. These are the sensitivity analysis on the coding of the outcome, the analysis of the learning curve, and the identification of the seed defect described above. The reported numbers were produced by running the released code, and the authors checked each number against the corresponding output file.

\section{Results}\label{sec:findings}

This section reports the association of individual fields with default, the performance of the classifiers, the comparison with simple rules, and the sensitivity analyses. The interpretation of these results is the subject of Section~\ref{sec:lacked}.

\subsection{Association of individual fields with default}\label{sec:univariate}

Table~\ref{tab:univariate} shows the default rate for the values of selected fields. These figures are counts and involve no model. Two observations follow. First, the judgements of the officer separate the two outcome classes almost completely. All 45 loans whose file records the previous loan as in arrears ended in default, compared with 4 of the other 44 loans. Market context, market reputation and the two activity fields have correlations of about 0.89 with default. These five fields are excluded from the main analysis (Section~\ref{sec:predictors}). Second, among the records, the type of security and the crop are the fields most strongly associated with default. All 49 defaults concern maize, and none of the 19 loans for other crops ended in default. None of the 16 loans secured by a real and personal guarantee ended in default. When single fields predict the outcome this closely, it is necessary to establish what these fields record before any model is interpreted.

Table~\ref{tab:univariate} and Figure~\ref{fig:correlation} rest on different codings and should not be compared directly. The table gives the correlation of default with an indicator for one value, and the figure gives its correlation with the whole scale. For market context the two correlations are 0.89 and 0.78. This difference is itself a finding. The ordinal scale assumes equal steps, whereas the data show a single step, since the default rate is 0.98 for the lowest value and 0.07 and 0.13 for the two others.

\begin{table}[t]
\TBL{\caption{Default rate by value of selected fields (89 matured loans). The column $\phi$ gives the correlation between default and an indicator for this value against all others. The last column gives the AUC of the field used alone, oriented so that it is at least 0.5. The AUC does not change when an ordered scale is recoded without changing its order. Figure~\ref{fig:correlation} uses the ordinal codings, so its correlations differ from $\phi$. The upper panel shows the five judgements of the loan officer, which are excluded from the main analysis (Section~\ref{sec:predictors}). Values held by fewer than five files are not shown.}\label{tab:univariate}}
{\fontsize{8}{10}\selectfont\setlength{\tabcolsep}{6pt}%
\centering
\begin{tabular}{llrrrrr}
\toprule
Field & Value & Files & Defaults & Default rate & $\phi$ & AUC \\
\midrule
\multicolumn{7}{l}{\emph{Judgements of the loan officer (excluded from the main analysis)}} \\
Appraisal of the previous loan & in arrears & 45 & 45 & 1.00 & 0.91 & 0.97$^{c}$ \\
Market context & lowest value & 46 & 45 & 0.98 & 0.89 & 0.94$^{c}$ \\
Market reputation & poor & 48 & 46 & 0.96 & 0.89 & 0.94 \\
Active in cultivation$^{a}$ & no & 48 & 46 & 0.96 & 0.89 & 0.94 \\
\midrule
\multicolumn{7}{l}{\emph{Records}} \\
Type of security & financial guarantee & 61 & 46 & 0.75 & 0.60 & 0.78 \\
 & real and personal & 16 & 0 & 0.00 & $-$0.52 & 0.70 \\
Crop$^{b}$ & maize & 70 & 49 & 0.70 & 0.58 & 0.74 \\
 & tomatoes & 14 & 0 & 0.00 & $-$0.48 & 0.68 \\
Recorded loan term & one month & 50 & 38 & 0.76 & 0.48 & 0.74 \\
Other activity & trading & 12 & 1 & 0.08 & $-$0.37 & 0.63 \\
\midrule
\multicolumn{7}{l}{\emph{Not a predictor}} \\
Sex & women & 27 & 19 & 0.70 & 0.20 & 0.59 \\
 & men & 62 & 30 & 0.48 & $-$0.20 & 0.59 \\
\midrule
All files & & 89 & 49 & 0.55 & & \\
\botrule
\end{tabular}\par

\vspace{4pt}{\fontsize{7}{9}\selectfont\raggedright
$^{a}$ Identical in every file to the field ``documentary evidence of activity supplied''.
$^{b}$ The maize category is identical in every file to the indicators ``income not recorded'' and ``debt ratio not recorded''.

$^{c}$ Computed on the whole ordinal scale, as the field enters the illustrative analysis. The appraisal is missing for two files. For every other field, the AUC is that of the indicator for the value shown.
\par}}
\end{table}

\subsection{Performance of the classifiers}\label{sec:performance}

Table~\ref{tab:performance} reports the main analysis, on the 16 distinct fields. The three logistic regressions reach AUC values between 0.80 and 0.84, the support vector machine reaches 0.86 and the random forest reaches 0.87. At the threshold of 0.5, the reference model produces 21 true negatives, 19 false positives, 1 false negative and 48 true positives. It identifies almost every default, but it classifies about half of the repaid loans as defaults, with a specificity of 0.53.

The conclusion does not depend on the family of model. The five classifiers lie between 0.80 and 0.87, and none approaches the values obtained with all fields. The reference model is at the lower end of this range. Its paired difference with the lasso is 0.04 (95 per cent interval 0.00 to 0.08), with the support vector machine 0.06 (0.01 to 0.13), and with the random forest 0.07 (0.00 to 0.15). DeLong's test gives $p$ values of 0.05 to 0.07 for these three comparisons. A small advantage of the more flexible models is therefore possible, and the sample is too small to establish either a difference or an equivalence. The random forest and the support vector machine differ by only 0.01 ($-0.04$ to 0.06).

The conclusion does not depend on the complexity of the model either. A rule with two conditions reaches 0.82, against 0.80 for the 26 parameters of the reference model (Section~\ref{sec:rules}). The performance that can be reached appears to be limited by the data and not by the models.

The account turnover would have changed this result for one classifier. When it is restored, the AUC of the random forest rises from 0.87 to 0.95, a paired difference of 0.08 (0.02 to 0.15), whereas that of the other classifiers changes by less than 0.01. On its own, the ratio of the turnover to the requested amount ranks the loans with an AUC of 0.94. Section~\ref{sec:readings} explains why this value does not measure prediction.

With all 24 fields, which include the judgements of the officer, the classifiers reach AUC values between 0.94 and 0.98, and the reference model misclassifies 5 of the 89 loans. This result is reported only as an illustration of what fields that cannot be dated can produce.

\begin{table}[t]
\TBL{\caption{Performance of the baseline and of the five classifiers on the 89 matured loans, estimated by fivefold cross-validation repeated ten times (Section~\ref{sec:evaluation}). Each loan is predicted by models that were fitted without it. The main analysis uses the 16 distinct fields, and the AUC is given with its 95 per cent bootstrap confidence interval. The last two columns are illustrations. They give the AUC when the account turnover is restored (17 fields) and with all 24 fields, including the judgements of the officer. Default is the positive class.}\label{tab:performance}}
{\fontsize{8}{10}\selectfont\setlength{\tabcolsep}{3.5pt}%
\centering
\begin{tabular}{lccccccc}
\toprule
 & \multicolumn{5}{c}{Main analysis, 16 fields} & \multicolumn{2}{c}{AUC, illustrations} \\
\cmidrule(lr){2-6}\cmidrule(lr){7-8}
Model & AUC & PR AUC & Brier & Bal.\ acc. & Spec. & 17 fields & 24 fields \\
\midrule
Baseline (default for all) & 0.50 [0.50--0.50] & 0.55 & 0.45 & 0.50 & 0.00 & 0.50 & 0.50 \\
Logistic regression (L2, $C = 1$) & 0.82 [0.71--0.92] & 0.75 & 0.15 & 0.79 & 0.68 & 0.82 & 0.96 \\
Logistic regression (L2, reference) & 0.80 [0.69--0.91] & 0.72 & 0.16 & 0.75 & 0.53 & 0.80 & 0.96 \\
Logistic regression (L1) & 0.84 [0.73--0.92] & 0.82 & 0.15 & 0.75 & 0.57 & 0.84 & 0.94 \\
Random forest & 0.87 [0.80--0.94] & 0.89 & 0.14 & 0.77 & 0.68 & 0.95 & 0.98 \\
Support vector machine & 0.86 [0.78--0.93] & 0.88 & 0.15 & 0.72 & 0.65 & 0.86 & 0.97 \\
\botrule
\end{tabular}\par}
\end{table}

The first row of Table~\ref{tab:performance} gives the values obtained by the baseline, which predicts default for every loan. These values are the references against which the classifiers should be compared. The accuracy of the baseline is 49/89, or 0.55, because 49 of the 89 loans ended in default. The accuracy of a model in this sample should therefore be compared with 0.55 and not with 0.50. The AUC of the baseline is 0.50, because a constant prediction cannot rank the loans. Its specificity is 0, because it never predicts repayment, and its balanced accuracy is 0.50.

The Brier score of the baseline is 0.45, and it is obtained as follows. The baseline assigns a probability of default of 1 to every loan. For each of the 49 loans that ended in default, the squared difference between the prediction and the outcome is 0. For each of the 40 loans that were repaid, it is 1. The mean over the 89 loans is therefore 40/89, or 0.45. A less extreme reference is a prediction equal to the default rate of the sample, 0.55, for every loan. Its Brier score is $0.55 \times 0.45$, or 0.25. The Brier scores of 0.14 to 0.16 obtained by the classifiers should be compared with this value of 0.25.

\subsection{Comparison with simple rules}\label{sec:rules}

A rule with two conditions performs as well as the reference model (Table~\ref{tab:rules}). The 16 predictors define 142 conditions of the form ``field equals value''. Within each training set of the cross-validation, the pair of conditions that best separates the outcomes was selected. The rule was then evaluated on the test fold. The same pair was selected in all 50 training sets. The first condition is that the monthly instalment has one particular value. The instalment takes one of three standard values in 68 of the 89 files, and the value selected is held by 28 files, of which 26 ended in default. The second condition is that a declared income is recorded, which is equivalent to a crop other than maize (Section~\ref{sec:sample}). The rule reaches an AUC of 0.82 on the test folds, with a 95 per cent confidence interval from 0.72 to 0.90, against 0.80 for the reference model. The paired difference is 0.01, with an interval from $-0.08$ to 0.12.

In the illustrative analysis with all fields, the same procedure selects the appraisal of the previous loan and the recorded income. The first condition applies to 45 files, all in default, and the second to 19 files, none in default. This rule reaches an AUC of 0.970 on the test folds, against 0.957 for the reference model, and the same pair is selected in 34 of the 50 training sets.

\begin{table}[t]
\TBL{\caption{Performance of rules based on two conditions, compared with the reference model. Rules chosen on all files are evaluated on the same files.}\label{tab:rules}}
{\fontsize{9}{11}\selectfont\setlength{\tabcolsep}{6pt}%
\centering
\begin{tabular}{llc}
\toprule
Predictor & Fitted & AUC \\
\midrule
\multicolumn{3}{l}{\emph{Main analysis, 16 fields}} \\
Rule with two conditions, chosen on all files & 2 conditions & 0.852 \\
Rule with two conditions, chosen in training sets & 2 conditions & 0.816 \\
Reference model & 26 parameters & 0.802 \\
\midrule
\multicolumn{3}{l}{\emph{Illustration, all 24 fields}} \\
Rule with two conditions, chosen on all files & 2 conditions & 0.979 \\
Rule with two conditions, chosen in training sets & 2 conditions & 0.970 \\
Reference model & 37 parameters & 0.957 \\
\botrule
\end{tabular}\par}
\end{table}

These rules are not proposed as better models. They show that the 26 parameters of the reference model recover information that two fields already contain. The role of the crop can be seen by restricting the analysis to maize. Among the 70 maize files, 49 loans ended in default, and the reference model reaches an AUC of 0.71, with a 95 per cent confidence interval from 0.53 to 0.86. Much of the performance on the whole sample therefore comes from the separation between maize and the other crops. The account turnover also matters more within maize. When it is restored, the AUC on the maize files rises to 0.85.

\subsection{Sensitivity analyses and subgroup audit}\label{sec:sensitivity}

The results change little under alternative codings of the outcome. When the seven loans ``repaid with difficulty'' are coded as defaults or excluded, the AUC of the reference model is 0.84 and 0.85 respectively, against 0.80 in the main analysis. When the 11 loans in progress are included under the provisional classification of the institution, the AUC is 0.79 and the sensitivity falls from 0.98 to 0.91. Details are given in Supplementary Section~S3.

Sex was not used as a predictor (Section~\ref{sec:predictors}). The errors of the reference model nevertheless fall unequally on women and men. Among the borrowers who repaid, 6 of the 8 women and 13 of the 32 men were classified as defaults. These counts illustrate a mechanism and do not estimate its size, because only eight women repaid (Fisher's exact test, $p = 0.12$). The mechanism is that withholding an attribute does not neutralise a model when other fields are correlated with it. Here, 21 of the 27 women and 29 of the 62 men have a loan of one month, and loans of one month default more often (Table~\ref{tab:univariate}). The loan term can therefore carry a difference between women and men into the predictions.

The proportions of borrowers classified as defaults should be read with care. They are 0.93 for women and 0.68 for men, against observed default rates of 0.70 and 0.48. The gap between the groups is almost the same in the predictions (0.25) as in the outcomes (0.22). Both proportions exceed the observed rates, by 0.22 and 0.19, because at the threshold of 0.5 the model classifies 67 of the 89 loans as defaults, which is 75 per cent against a base rate of 55 per cent. Most of the apparent amplification is therefore a general excess of predicted defaults and is not specific to women.

The difference can be audited only if the attribute is collected. The observed difference in default rates is itself uncertain in a sample of this size (Fisher's exact test, $p = 0.066$). Among the borrowers whose previous loan was appraised as in arrears, every woman and every man defaulted. Among the others, the default rates are low in both groups. We draw no conclusion about the cause of the difference or about which group is advantaged. The cross-tabulations of sex with the loan term and with the appraisal of the previous loan are given in Supplementary Section~S4. The cross-tabulation with the crop is not shown, because some of its cells contain fewer than five files.

The effect of the sample size was examined with a learning curve. On a fixed test set of 25 files, the mean AUC of the reference model over 40 replicates is 0.83 with 26 training files. It is also 0.83 with 64 training files (Supplementary Figure~S2). With all fields, the corresponding values are 0.98 and 0.97. The test set is small, so this analysis supports only a limited conclusion. Within the range that can be examined, additional files produced by the same process do not change the result.

\section{Omissions in the database and their consequences}\label{sec:lacked}

An AUC describes how well the two outcome classes can be separated in this table of data. This holds for the AUC of 0.96 with all fields and for the AUC of 0.80 to 0.87 on the 16 distinct fields. Additional information is needed before it can be interpreted as a statement about lending. Table~\ref{tab:lacked} lists nine elements of information. For each element it gives the state of the database, the consequence for the analysis, the lending decision that is affected, and the record that the institution holds. The following subsections discuss the elements in the same order.

As stated in the introduction, the omissions explain why the result cannot be interpreted or used, and with one exception they do not explain why the AUC is high. The exception concerns the first element. The judgements of the officer and the account turnover may have been recorded after the outcome of the current loan was known. In that case the absence of dates conceals a form of leakage, and the result is an artefact. This is why these fields are excluded from the main analysis.

\begin{table}[t]
\TBL{\caption{Information required for credit scoring, the state of the database studied here, and the consequences. A decision is marked as blocked when it cannot be supported without the information.}\label{tab:lacked}}
{\fontsize{8}{10}\selectfont\setlength{\tabcolsep}{3.5pt}%
\centering
\begin{tabularx}{\textwidth}{@{}>{\raggedright\arraybackslash}p{2.3cm} L L >{\raggedright\arraybackslash}p{2.2cm} L@{}}
\toprule
Information required & State of the database & Consequence for the analysis & Decision affected & Record held by the institution \\
\midrule
Predictors dated relative to the decision & No dates & It cannot be established whether the judgements of the officer and the account turnover were recorded before the decision or after the outcome, and these fields had to be excluded & Approval (blocked) & Paper files and accounting system \\
Dated outcomes and repayment history & Final status only & Default is known only as a final state, and no observation period can be defined & Monitoring (blocked) & Reports of field visits and accounting software \\
Refused applications & None & The approval of new applicants cannot be evaluated, and the default rate does not apply to the portfolio & Approval of applicants now refused (blocked) & Paper archives at the branches \\
Loan terms and the scale that sets them & Requested and granted amounts equal in 96.6 per cent of files, scale not collected & The effect of loan size cannot be studied & Loan sizing (blocked) & Technical sheet, a standing internal document \\
Distinct fields of known provenance & Three pairs of fields identical in every file & The removal of single fields is uninformative, and one judgement may appear as several independent items & All decisions & Layout of the appraisal form \\
Facts separated from judgements & Market reputation combines records and opinions in one score & The judgement of the officer enters the model as if it were a fact & All decisions & Components known to the officer \\
Identifier of the credit product & None, with loan term as the only proxy & At least two credit products are pooled & All decisions & Known to the officer who opened the file \\
Financial variables for every file & Income and debt ratio missing in 79 per cent of files, recorded only for crops other than maize & Missingness acts as an indicator of the crop & All decisions & Estimate of crop revenue made by the officer \\
Adequate sample size & 40 events in the smaller class for 26 parameters & Wide intervals and unstable subgroup estimates & All decisions & Further files beyond the 100 sampled \\
\botrule
\end{tabularx}\par}
\end{table}

\subsection{Dates of the predictors}\label{sec:readings}

No field in the database carries a date, and the spreadsheet was completed by the loan officers from archived files after the outcomes were known (Section~\ref{sec:assembly}). For no field can it be established whether the value was copied from a document produced before the decision, written from memory with the outcome already known, or gathered inaccurately. This matters most for the judgements of the officer, and above all for the appraisal of the previous loan, the field most strongly associated with default. According to the design of the appraisal form, this field describes the repayment of an earlier loan and is completed when the application is examined, before the decision. All 45 loans whose file records the previous loan as in arrears ended in default.

This result is difficult to reconcile with the account that the loan officer gives of the lending process. The officer states that applicants of established poor standing are not financed, and that past repayment is one component of standing. If the field was completed before the decision, the institution approved 45 applicants whom its own appraisal had rated as poor payers, and every one of them defaulted. Three explanations are possible. The internal evidence is most consistent with the first, but only the paper files can confirm it.

The first explanation is that the field in fact describes the current loan. The files were transcribed after the loans had reached their outcome. The officers who transcribed them knew the outcome and may have entered or revised the appraisal accordingly. The 11 loans that were still in progress at transcription provide a test, because their entries cannot have been influenced by an outcome that had not occurred. We call this comparison the open-outcome control. All 11 loans carry the best possible rating, with a mean of 2.00 on a scale from 0 to 2 against 0.84 for the matured loans. This difference is not sufficient by itself, because most of the 11 loans concern crops other than maize. The matured loans for these crops also have high ratings, with a mean of 1.84, and 16 of the 19 have the best one. A more informative comparison concerns the borrowers in difficulty. The institution already classified six of the 11 loans as distressed, and all six carry the best rating. Among the 49 matured loans that ended in default, 45 are rated as in arrears and only two carry the best rating. The appraisal thus separates the outcomes almost perfectly where they were known at transcription, and not at all where they were still open. This is the pattern that would be expected if a poor rating was entered only when a loan had ended in default. The evidence remains limited, since it rests on 11 loans, a provisional classification and a different mix of crops. Under this explanation, the field restates the outcome. The appraisal would then transmit the outcome to the model through the record itself, which is a form of leakage that no precaution in the analysis can detect, and the high accuracy would be an artefact.

The second explanation is that some of the 45 loans are restructurings, in which the current loan reschedules an earlier loan that was already in arrears. The approval of these loans would not contradict the account of the officer, because the decision was to recover an existing debt and not to extend new credit. The perfect default rate would then be partly mechanical, and the sample would combine new loans with restructured loans.

The third explanation is that the field is accurate and was completed before the decision, and that the institution lent to applicants with poor repayment records in spite of its stated policy. The officer notes, for example, that a doubtful project may be accepted on the strength of a security that is easy to realise. In this case the field is a usable predictor. A rule refusing these 45 applicants would have avoided 45 of the 49 defaults without refusing any borrower who repaid.

The second and third explanations account less well for the ratings of the six distressed loans, but they cannot be excluded. The paper files and the accounting system would decide between the explanations, because they show when the appraisal was written and which loans are restructurings. This check is not possible for us. The institution keeps this information in separate records (paper files, appraisal sheets and accounting entries) and not in a single table, and our access to these records ended with the placement.

Because the most consistent explanation is that the field restates the outcome, and because the database cannot settle the question, we exclude the appraisal of the previous loan from the main analysis. The four other judgements of the officer are market reputation, activity in cultivation, documentary evidence and market context. They were transcribed in the same way, and they are strongly correlated with the appraisal and with one another (Figure~\ref{fig:correlation}). We exclude them as well. The analysis with all fields is reported only as an illustration of what undated fields can produce (Section~\ref{sec:performance}).

The account turnover of the past 12 months raises the same question in another form. The field is a total of credits (Section~\ref{sec:records}). If the 12 months include the loan, this total contains the disbursement, and it also contains the deposits made to repay the loan. The ratio of the turnover to the requested amount would then be 1 plus the fraction repaid, if the account received no other credit. It could not fall below 1, and it would be slightly above 2 for a loan repaid with interest. An alternative explanation is that a low ratio simply indicates a borrower with a large debt relative to the activity of the account. This would make the field a legitimate predictor, and it would impose neither a minimum of 1 nor a concentration near 2.

We analyse this ratio and not the amount itself. The amount is the most skewed variable in Table~\ref{tab:descriptives}, and the five largest accounts hold 72 per cent of the total. Its Pearson correlation with default, $-0.31$, therefore depends on a few accounts and understates the association, since the rank correlation is $-0.74$.

The data agree with the first reading (Supplementary Section~S8). None of the 89 ratios is below 1. For the defaulted loans the median is 1.3, and 32 of the 49 ratios lie between 1.0 and 1.5. For the repaid loans, 21 of the 40 ratios lie between 2.1 and 2.3, and no matured loan has a ratio between 2.3 and 3. The upper tail cannot come from the loan alone, since a quarter of the repaid ratios exceed 4.8. In principle this tail could be informative. In this sample, however, it adds nothing to the crop. All 15 ratios of 3 or more belong to loans for crops other than maize, a group without any default that the crop field already identifies. Among the 21 repaid maize loans, 19 have a ratio between 2.1 and 2.3. Two further comparisons are not decisive. The first concerns the loan term. The ratio of the defaulted loans hardly varies with the loan term, with a median of 1.3 for one month and 1.4 for longer terms, but 87 of the 89 terms do not exceed six months and could be contained in a period of 12 months. The second is the open-outcome control. The median ratio of the 11 loans in progress is 1.7, against 5.1 for the matured loans for crops other than maize, the group to which most of the 11 belong. A lower ratio is expected if these loans were still being repaid. However, one ratio is below 1. This could arise if the loan had been disbursed only in part, and it could also indicate that the 12 months do not always include the loan. For most files the field therefore appears to measure the repayment of the loan and not to predict it. We exclude it from the main analysis for the same reason as the judgements. A total of the credits to the account over a period that ends on the date of the application would be a legitimate predictor, and the accounting system could supply it.

The absence of dates affects the approval decision. A model that is used to decide which applicants to approve must rely on predictors that were recorded before the decision, and this can be verified only if the predictors are dated.

\subsection{Repayment history}\label{sec:monitoring}

The database records the outcome of each loan as a final state, which is either repayment or default under the rule of 90 days. It contains no date of origination, disbursement, instalment or incident. The analysis could therefore use only a binary outcome, and no observation period could be defined. This had three consequences. The 11 loans in progress had to be excluded or included under a provisional classification (Section~\ref{sec:sensitivity}). The seven loans ``repaid with difficulty'' could not be classified more precisely, because the database does not indicate how late the repayment was or when the difficulty arose. Finally, it is not possible to determine for any loan when the default became apparent or whether any recorded information preceded it.

These omissions prevent the use of the data for monitoring. Monitoring asks whether an approved borrower is deteriorating. This is a question about change over time, and it cannot be addressed with final states alone. The institution holds the necessary records. Disbursement takes place in tranches linked to crop stages, the reports of scheduled and unannounced visits give the date of each incident, and the accounting software holds the repayment schedule.

\subsection{Refused applications}\label{sec:refusals}

The sample contains approved loans only. It provides no information on the applicants who were refused at any of the five stages. Three consequences follow. First, the default rate of 55 per cent describes this sample of approved loans and is not an estimate of the risk of the portfolio. No default rate or calibration estimated here can be transferred to the portfolio. Second, a model estimated on approved loans provides no information on applicants who resemble those who were refused. These are the applicants whom a lender wishing to extend credit would need to assess. Third, the committees complete and modify files before approval (Section~\ref{sec:process}). The approved files are therefore not identical to the applications as they were submitted, and the modifications were not recorded.

These omissions prevent the use of the data for the approval of applicants who are currently refused. This form of the approval decision requires information on at least some refused applicants (Section~\ref{sec:locks}). The institution keeps every file at the branch, and refused files are archived on paper. They have not been digitised.

\subsection{Loan terms and the lending scale}\label{sec:terms}

The granted amount equals the requested amount in 96.6 per cent of the files, and only three files show a reduction. The technical sheet, which sets credit ceilings by crop and area, was not collected. The account of the officer is compatible with this near identity. Amounts are revised downwards only after the area and the crop have been checked against the scale, so a request that lies within the scale may be granted unchanged. It is also possible that the requested amount was copied from the granted amount during transcription, which the application forms would show. In either case, the difference between the requested amount and the granted amount cannot be interpreted as a signal of risk. Where a scale sets the ceiling, the discretion of the lender lies in departures from the scale, and these cannot be measured without the scale.

These omissions prevent the use of the data for loan sizing. The amount that a borrower can sustain is a causal question, because the granted amount itself influences repayment. The question can in principle be addressed with methods for continuous loan treatments \citep{zhao2025}, but these methods require variation in terms and a record of how the terms were set. In this institution, credit rationing in the sense of \citet{stiglitz1981} appears to operate through the adjustment of files more than through refusal. Committees complete files, and amounts are set against the scale. Guarantors are required of every borrower and are therefore not part of this adjustment. The question would become answerable if the database recorded the scale, the requested, granted and disbursed amounts, and each adjustment with its reason. The technical sheet is a standing internal document, and the requested amount appears on every application form.

\subsection{Duplicated fields and field provenance}\label{sec:identical}

Three pairs of fields with different names hold identical values in every one of the 89 files. The first pair consists of the field recording whether the borrower was active in cultivation during the three preceding seasons and the field recording whether documentary evidence of activity was supplied. The second pair consists of the indicators that the declared income and the debt ratio were not recorded. The third pair consists of the field recording an outstanding debt at another lender and the field recording the instalment owed to that lender. Both are noted when the application is examined, and only three borrowers have such a debt. The 24 fields therefore correspond to only 21 distinct predictors. In addition, the indicator that income was not recorded coincides with one category of the crop field, since income is missing exactly for the maize files.

\begin{figure}[!tp]
\FIG{\includegraphics[width=0.85\textwidth]{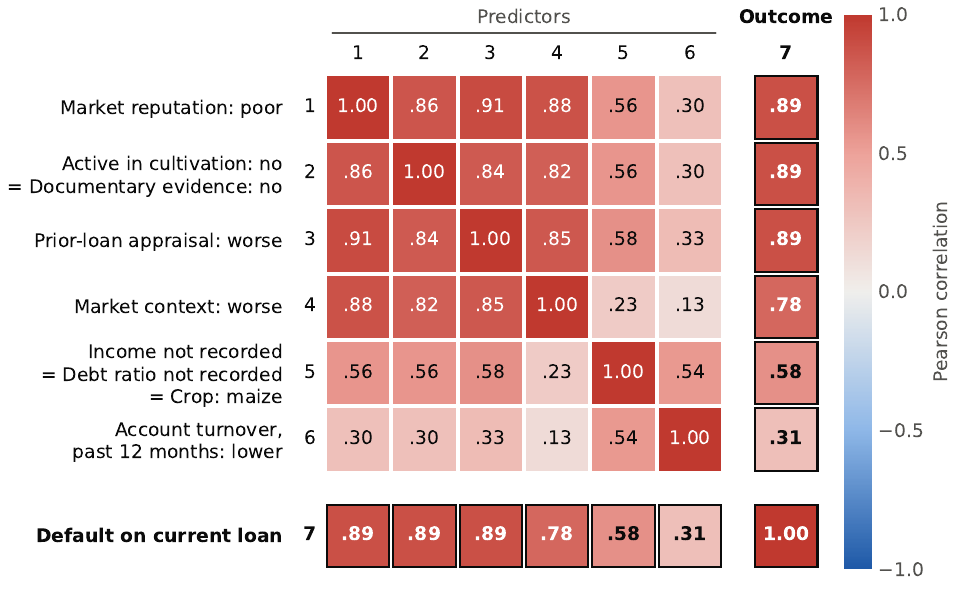}}
{\caption{Pearson correlations among selected fields, and between each of them and the outcome, default on the current loan (89 files). The fields shown are the five judgements of the officer, the account turnover of the past 12 months, which are all excluded from the main analysis, and the indicator that coincides with the maize crop. The outcome is set apart in the last row and column. Fields that are identical in every file are shown as a single row that carries all their names. Every field is oriented so that it correlates positively with the judgements of risk. The appraisal of the previous loan and market context are ordinal scales on which higher values are better, and account turnover is higher for lower risk, so their signs are reversed. The turnover is shown as an amount, and its correlations are reduced by a few very large accounts (Section~\ref{sec:readings}). The correlations of these two scales with default are lower than the $\phi$ coefficients of Table~\ref{tab:univariate}, which concern a single value. The two fields on debts at another lender are not shown, because only three files record such a debt. The columns are numbered in the same order as the rows}\label{fig:correlation}}
\end{figure}

These identities are not visible when fields are ranked by their correlation with the outcome. In that ranking, four fields have a correlation of about 0.89 with default (Section~\ref{sec:univariate}) and appear to provide convergent evidence from independent sources. The correlations among the predictors give a different picture (Figure~\ref{fig:correlation}). Two of the four fields are identical. The other two, market reputation and the appraisal of the previous loan, have correlations between 0.84 and 0.91 with the identical pair and with each other, once every field is oriented so that higher values indicate higher risk. Market context is the personal judgement of the officer on the market conditions faced by the applicant, and its correlations with the same fields lie between 0.82 and 0.88, against 0.23 with the maize indicator. This pattern suggests that a single overall judgement of the applicant may have influenced several entries.

Two explanations of the identity of the two activity fields are possible. The first is that both fields record the same act of the officer during the appraisal. All 48 borrowers recorded as not having cultivated in the three preceding seasons are also recorded as having at least three years in the occupation. If the occupation is farming, the field is unlikely to record a fact about farming activity. It may instead record that the officer could not establish the activity, and the same information would then have been entered a second time under the heading of documentary evidence. This interpretation agrees with the account of the officer, in which the standing of an applicant depends partly on willingness to provide documents. The occupation may be trading for the loans with a term of one month. However, the same pattern is found among the 39 longer loans, which are more plausibly crop finance. All 10 borrowers in this group who are recorded as not having cultivated have at least three years in the occupation. The second explanation is that one column was copied from the other during transcription, or that the same value was entered in both whenever nothing could be established. The paper files would show whether the two fields exist separately on the appraisal form.

The duplication and the strong correlations make the usual robustness check uninformative. Table~\ref{tab:ablation} shows, for the illustrative analysis with all fields, the AUC of the reference model after the removal of the five fields whose correlation with default exceeds 0.70. These five fields are the judgements of the officer. The removal of any single field leaves the AUC between 0.95 and 0.97, and these differences are well within the confidence intervals. The removal of all five fields together lowers the AUC to 0.80. The result is the same when the duplicated fields have first been removed. With 21 distinct predictors, the removal of any one of the four remaining strong fields gives an AUC of 0.95 to 0.96, and the removal of all four gives 0.80. An analyst who applied the usual check would conclude that the model does not depend on any single field. Measures of importance based on removal are known to be unreliable when predictors are correlated \citep{strobl2008,hooker2021}. This case illustrates one origin of such correlation, which is the recording of one judgement under several headings. The AUC of 0.80 that remains after the removal of the five judgements is the same as that of the reference model in the main analysis, which also excludes the duplicated fields and the account turnover (Section~\ref{sec:performance}). It is largely explained by the crop, since the maize indicator alone reaches 0.74.

\begin{table}[t]
\TBL{\caption{Illustrative analysis with all 24 fields: AUC of the reference model after the removal of the five fields whose correlation with default exceeds 0.70, which are the judgements of the officer, with 95 per cent confidence intervals.}\label{tab:ablation}}
{\fontsize{9}{11}\selectfont\setlength{\tabcolsep}{6pt}%
\centering
\begin{tabular}{lcc}
\toprule
Variable set & Variables & AUC \\
\midrule
Full model (reference) & 24 & 0.96 [0.89--1.00] \\
Without market reputation & 23 & 0.95 [0.89--1.00] \\
Without one of the two identical activity fields$^{a}$ & 23 & 0.95 [0.88--1.00] \\
Without the appraisal of the previous loan & 23 & 0.97 [0.92--1.00] \\
Without market context & 23 & 0.96 [0.89--1.00] \\
Without all five fields & 19 & 0.80 [0.68--0.90] \\
\botrule
\end{tabular}\par

\vspace{4pt}{\fontsize{7}{9}\selectfont\raggedright
$^{a}$ The result is the same whichever of the two fields is removed.
\par}}
\end{table}

Duplicated fields do not increase the AUC. They conceal its origin, because one judgement appears as several independent items and the check that is designed to detect dependence on one field detects none. Our initial checks covered leakage, nesting, metrics and seeds, but they did not cover the distinctness of the columns. This deficiency does not by itself prevent any lending decision, but it affects the interpretation of any score. If each field had been labelled with the form, the stage and the author of the entry, the identity would have been apparent without any statistical test.

\subsection{Facts and judgements}\label{sec:judgements}

The field translated as market reputation combines experience, an enquiry in the neighbourhood, the quality of past repayment and cooperativeness during the appraisal (Section~\ref{sec:records}). The database does not indicate which of these elements determined a given score. As reported above, this field is strongly correlated with default, with the activity fields and with the appraisal of the previous loan, and market context is strongly correlated with the same fields.

The consequence is that the judgement of the officer enters the model in the same way as a recorded fact, and the model may reproduce that judgement without adding information to it. The database does not allow the recorded elements to be separated from the opinion. This omission does not make any lending decision impossible. However, a score that reproduces the assessment of the officer does not provide the lender with an independent assessment. The components are known to the officer and could be recorded separately on the appraisal sheet.

\subsection{Credit product}\label{sec:product}

As noted in Section~\ref{sec:sample}, the loan terms indicate that the sample combines at least two credit products, and no field identifies the product. This heterogeneity explains part of the result of the main analysis. If the models discriminated only by separating loans of one month from seasonal loans, discrimination would disappear within each group. It weakens without disappearing. The reference model was fitted within each group under the same protocol. The AUC is 0.65 among the 50 loans with a term of one month, and 0.76 among the other 39 loans. The loan term alone reaches 0.74. The confidence intervals are wide, from 0.38 to 0.89 and from 0.59 to 0.90.

The absence of a product identifier limits the use of the result and not its validity. A default rate, a calibration or a rule estimated on a mixture of two products applies exactly to neither product. In addition, each lending decision is specific to a product. A seasonal loan can be monitored against a crop calendar, for example, and a trading loan cannot. The product of each file is known to the officer who opened it.

\subsection{Financial variables}\label{sec:proxies}

The declared income and the debt ratio are available for 19 of the 89 files. These are the 19 files for crops other than maize, none of which ended in default (Section~\ref{sec:sample}). The two variables could not be used as predictors and were replaced by indicators of their absence, which coincide with the maize indicator (Section~\ref{sec:identical}). The variable that was intended to measure repayment capacity therefore entered the analysis as a marker of the crop. The second condition of the rule in Section~\ref{sec:rules}, that an income is recorded, appears to be a statement about creditworthiness. It is in fact the statement that no borrower growing a crop other than maize defaulted.

This omission does not by itself make any lending decision impossible. However, every decision requires a measure of repayment capacity, and in this database the measure is absent for the group that contains all the defaults. According to the officer, repayment capacity is estimated during the appraisal from the crop, the area, the expected harvest and current prices. If this is done for every applicant, the estimate exists in the paper files of the maize borrowers and was not transcribed. We could not establish why (Section~\ref{sec:sample}).

\subsection{Sample size}\label{sec:samplesize}

The smaller outcome class contains 40 loans, and the reference model estimates 26 parameters. The sample size accounts for the width of all the confidence intervals reported here and for the instability of the subgroup estimates, including the comparison between women and men. The learning curve reported in Section~\ref{sec:sensitivity} indicates that, within the range that can be examined, more files produced by the same process would not change the result. An adequate sample size is therefore a necessary condition for all three lending decisions, but it is not a sufficient one. A larger extraction with the same fields, without dates and without refused applications, would have the same deficiencies as the present database. Further files exist beyond the 100 that were sampled.

\section{Data requirements for credit scoring}\label{sec:framework}

The preceding section shows that no choice of model could have compensated for the omissions in the database. The remedy lies at the stage that precedes extraction. This section states which records each lending decision requires, describes two checks that can be applied before modelling, and explains how the specification is intended to be used.

The specification is constructed from a single case. It has not been applied prospectively at another institution and has not been submitted to expert review. Reporting guidelines in related fields are validated through systematic review and Delphi rounds \citep{gattrell2024}, and we propose the same route for this specification.

\subsection{Requirements specific to each decision}\label{sec:locks}

The term credit scoring covers at least three decisions, and these decisions do not require the same data. The distinction is standard in the credit scoring literature, where application scoring and behavioural scoring are treated separately \citep{thomas2002}. It is rarely carried over into data requirements in the machine learning literature on low income settings. Table~\ref{tab:locks} lists, for each decision, the records without which the decision cannot be supported, together with the situation of the database studied here.

Approval is the decision to grant or to refuse an application, and it takes two forms. The first form asks which of the applicants who are currently approved should be refused. Because the outcomes of approved loans are observed, data on approved loans are sufficient for this form, provided that every predictor was recorded before the decision. This is the logic of the contraction technique of \citet{lakkaraju2017}. The second form asks which of the applicants who are currently refused could be approved. It requires outcomes for some of these applicants. Such outcomes can be observed only if some refused applicants are accepted experimentally. Otherwise they must be inferred under explicit assumptions. Digitised refused applications are necessary in both cases, but they provide features and not outcomes.

Monitoring asks whether an approved borrower is deteriorating. The selective labels problem does not arise, but the question concerns change over time and requires dated records of repayment. Loan sizing asks what amount and what terms a borrower can sustain. It is a causal question, because the granted amount influences repayment, and it requires variation in loan terms together with the scale that produced them.

\begin{table}[t]
\TBL{\caption{The three lending decisions, the records that are indispensable for each, and the situation of the database studied here.}\label{tab:locks}}
{\fontsize{8}{10}\selectfont\setlength{\tabcolsep}{3.5pt}%
\centering
\begin{tabularx}{\textwidth}{@{}>{\raggedright\arraybackslash}p{2.2cm} L L L@{}}
\toprule
Decision & Question & Indispensable records & Database studied here \\
\midrule
Approval among applicants now approved & Which of the applicants who are now approved should be refused? & Outcomes of approved loans. Predictors with the date at which each was recorded, showing that it precedes the decision. & Not established, because the date of the strongest predictor is unknown (Section~\ref{sec:readings}) \\
\addlinespace
Approval of applicants now refused & Which of the applicants who are now refused could be approved? & Refused applications with the stage and the reason of refusal. Outcomes for some refused applicants, or explicit assumptions for inferring them. & Not possible, because no refused application was collected (Section~\ref{sec:refusals}) \\
\addlinespace
Monitoring & Is an approved borrower deteriorating? & Dates of disbursements, instalments, incidents and final status. A stated observation period. & Not possible, because no date was collected (Section~\ref{sec:monitoring}) \\
\addlinespace
Loan sizing & What amount and what terms can the borrower sustain? & Requested, granted and disbursed amounts. The lending scale. Adjustments with their reasons. & Not possible, because the scale was not collected and the amounts hardly vary (Section~\ref{sec:terms}) \\
\botrule
\end{tabularx}\par}
\end{table}

The database studied here therefore supports none of the three decisions with certainty. For the first form of the approval decision, the conclusion depends on a fact that we could not establish. In this sample, a rule refusing every applicant whose previous loan was appraised as in arrears would have avoided 45 of the 49 defaults without refusing any borrower who repaid. This holds only if the appraisal was recorded before the decision. If it was recorded after the outcome, the rule has no predictive value (Section~\ref{sec:readings}). On the 16 distinct fields, the classifiers rank the loans with an AUC of 0.80 to 0.87. The reference model flags almost every default, but it also flags about half of the borrowers who repaid. The analysis reported in this paper is a retrospective study of the factors associated with default among matured and approved loans of at least two credit products. This is a legitimate exercise, but it differs from the exercise that credit scoring studies usually claim to perform.

\subsection{Requirements common to all decisions}\label{sec:common}

Five further requirements apply to every decision. A decision does not become impossible when they are not met, but the interpretation of any score is affected.
\begin{enumerate}
  \item Each field should have a documented provenance, which consists of the form, the stage of the process and the author of the entry, and no two fields should record the same information (Section~\ref{sec:identical}).
  \item Each field should be identified as a fact or as a judgement, and composite assessments should be recorded by component (Section~\ref{sec:judgements}).
  \item Each file should identify the credit product (Section~\ref{sec:product}).
  \item The variables used to assess repayment capacity, such as crop, area, expected quantities and prices, should be recorded for every file, and the proportion of missing values should be reported for each of them (Section~\ref{sec:proxies}).
  \item Sensitive attributes such as sex should be recorded and kept outside the model, so that its predictions can be audited (Section~\ref{sec:sensitivity}). This is the one requirement that the database studied here satisfied.
\end{enumerate}

The number of files is a further condition. It depends on the decision and on the number of parameters to be estimated, and it should be stated together with the decision as the number of outcomes of each kind that are needed (Section~\ref{sec:samplesize}). Requirements of governance, such as a legal basis, consent and a documented extraction protocol, apply to any extraction of personal data and lie outside the scope of this paper.

\subsection{Two checks before modelling}\label{sec:diagnostics}

Two checks would have revealed the main difficulties of this database before any model was fitted. Both require very little computation.

The first check verifies that the fields are distinct. For every pair of fields, the analyst tests whether the two fields divide the files into the same groups, and then compares the number of distinct divisions with the number of fields. In our data, the 24 candidate predictors produced 21 distinct divisions, that is, 21 distinct fields. The check should also cover the case in which a binary indicator coincides with one category of another field. The identity between the indicator of missing income and the maize category was found in this way. A number of distinct divisions smaller than the number of fields does not show which field is redundant or why. It shows that the forms must be consulted, and that results based on the removal of fields cannot be relied upon until this has been done.

The second check compares the model with simple rules. The analyst first tabulates the outcome against each field, as in Table~\ref{tab:univariate}. Then, within each training set, the rule with one or two conditions that best separates the outcomes is selected and evaluated on the test fold, and its performance is reported next to that of the model. In our data, the rule reached an AUC of 0.82 on the test folds, against 0.80 for the reference model, and 0.970 against 0.957 with all fields. A model that does not perform better than such a rule has not been shown to use more than one or two fields. Attention should then turn to those fields, and in particular to what they record, who entered them and when.

Neither check replaces the documentation of provenance. Both indicate when it must be obtained, and both can be carried out by the analyst alone on the table as received. The released code provides each check as a function that takes a table as its input, together with a function for the open-outcome control of Section~\ref{sec:readings}.

\subsection{Use of the specification}\label{sec:use}

The specification is intended to be applied before extraction, jointly by the persons who will analyse the data and the persons who hold them. It proceeds in four steps. The decision to be supported is named. The records that are indispensable for this decision are identified from Table~\ref{tab:locks}, and it is established whether the institution can provide them. The number of outcomes required is stated. The extraction is then specified field by field, with the common requirements of Section~\ref{sec:common} taken into account.

The result consists of a list of fields to extract and a statement of the questions that the extraction will not be able to answer. This statement should be written before the data are assembled, because the limits of the data can no longer be changed afterwards. The specification is read from the decision to the variables. An analysis that starts from the available data and looks for a question that they might answer reproduces the convenience sampling examined in this paper.

\subsection{What transfers beyond this case}\label{sec:transfer}

The specification comes from one case and has not been validated. Four findings of the study have a wider scope, because they concern methods and mechanisms and not the institution. They also hold whether the undated fields were written before the decision or after the outcome.

First, the usual robustness check can approve a model that depends on one group of related fields. In our illustrative analysis, the removal of any single field leaves the AUC between 0.95 and 0.97, and the removal of the five judgements together lowers it to 0.80 (Table~\ref{tab:ablation}). The five fields may express one overall judgement recorded under several headings. Fields that are strongly correlated should be removed together.

Second, the two checks of Section~\ref{sec:diagnostics} detect this situation before modelling. They require only the table itself, and they can be applied to any table of predictors and outcomes.

Third, withholding a sensitive attribute does not neutralise a model when other fields are correlated with it. In our data the loan term is such a field (Section~\ref{sec:sensitivity}). The attribute must be collected and kept outside the model so that the errors can be compared between groups.

Fourth, records whose outcome was still open at transcription form a natural control group for detecting fields written after the fact. We call this the open-outcome control. It can be used in any domain in which records are assembled retrospectively and some outcomes are still open. The comparison of means is not sufficient, because the open records may differ from the others in composition, as they do here for the crop. The analyst should compare records of the same kind, and should examine whether the field is still associated with early signs of the outcome among the open records. A field that separates the outcomes only where they were already known requires an examination of its provenance. The result is an indication and not a proof.

\section{Implications for policy and practice}\label{sec:implications}

A measure of discrimination summarises how well the outcome can be separated in a sample. It becomes informative about lending only when the composition of the sample and the content of the records are known. The two figures cited in the introduction illustrate this in different ways. The first is an accuracy that is lower than the accuracy of a constant prediction, which is explained by the choice of measure. The second is our own AUC with all fields, which is close to its maximum and which the database does not allow us to interpret. These remarks concern what such figures can establish in the absence of a description of the data. They do not concern the merits of either study.

\subsection{Lending institutions}

Most of the missing information is already held by the institution, so the following recommendations involve little cost.
\begin{itemize}
  \item Refused applications are kept in the branch archives. They can be digitised together with the stage and the stated reason of refusal.
  \item Dated information on repayment is produced by the accounting system and by the reports of field visits. It can be extracted.
  \item The technical scale that sets credit ceilings is a standing internal document.
  \item The credit product of each file is known to the officer who opened it.
  \item The components of the assessment that the officer makes of an applicant can be recorded separately on the appraisal sheet.
  \item Any extraction for analysis should use the records as they stood at the time of the decision, or should record when each field was written. A total of account credits should end on the date of the application.
\end{itemize}

These measures require no new instruments and place no additional burden on borrowers. They require that the purpose of the data be decided before extraction. The extension of lending to applicants who are currently refused is an exception. It also requires either a small and deliberate programme in which some marginal applicants are accepted so that their outcomes can be observed, or an explicit strategy of reject inference with stated assumptions \citep{kozodoi2025}. This is a decision of lending policy with costs and ethical implications, and it is not a matter of data extraction.

\subsection{Supervisors and funders}

When a lender, a vendor or a funded project presents a scoring model, a high performance figure should not be accepted as evidence that the model is fit for a decision. A supervisor or a funder can ask the following five questions before relying on such a figure.
\begin{enumerate}
  \item Which decision is the model intended to support, among approval, monitoring and loan sizing?
  \item Do the data include refused applicants and, if they do not, how is their absence handled?
  \item When was each predictor recorded in relation to the decision and to the outcome?
  \item Which fields record a judgement of a loan officer, and which record facts?
  \item Has it been verified that the predictors are distinct and that a simple rule does not perform as well as the model?
\end{enumerate}

If the developers of a model cannot answer these questions, the meaning of its reported performance has not been established.

\subsection{Research and publication}

Prediction studies in medicine are expected to describe how the cohort was assembled \citep{collins2015}, and documentation frameworks ask what a dataset contains \citep{gebru2021,pushkarna2022}. Neither requires a credit scoring study to describe the sequence of decisions that produced its sample, or to state which lending decision its data can support. We suggest that both should be required. A study that cannot state at which stages observations were excluded, or when its predictors were recorded, has not established the meaning of its performance figures. The two checks described in Section~\ref{sec:diagnostics} involve little cost and could be reported routinely, as could the open-outcome control when some outcomes are still open.

\section{Limitations}\label{sec:limitations}

The most important limitation concerns the timing of the fields. Three questions remain open (Section~\ref{sec:readings}). We do not know whether the judgements of the officer were recorded before the outcome was known. We do not know which loans are restructurings of earlier loans. We do not know which period the account turnover covers. The cause of the identity between fields is also not established. The paper files and the accounting system would answer these questions, and our access to them has ended. The internal evidence suggests that the judgements restate the outcome and that the account turnover contains the loan, but it does not prove either. We have therefore excluded these fields. This removes the main suspected sources of leakage, but it may also remove legitimate predictors.

A second limitation concerns the order of the analysis. The examination of individual fields, the check for identical fields and the comparison with simple rules were carried out after the models had been fitted. If they had been carried out first, the nearly complete separation of the outcome by single judgements would have been detected before any modelling, and the duplicated fields would have been removed. The checks proposed in Section~\ref{sec:diagnostics} follow from this experience.

The study describes one institution through a convenience sample of approved loans. The default rate of 55 per cent is not an estimate of portfolio risk, the calibration of the models cannot be transferred to other data, and the sample combines at least two credit products that no field distinguishes.

The sample is small. All intervals are wide and all subgroup estimates are unstable, which a penalty cannot correct. The learning curve, which suggests that more files from the same process would not change the result, provides only weak evidence. We do not know why the income estimate was recorded only for the 19 files for crops other than maize. The description of the lending process rests on the written answers of one practitioner. These answers document a process and do not constitute a qualitative study of lending practice. Finally, the specification was constructed from the database that motivated it and has not been evaluated elsewhere.

\section{Conclusion}\label{sec:conclusion}

Models estimated on all the transcribed fields of the loans of one Cameroonian microfinance institution rank borrowers with an AUC of 0.96. This figure rests on judgements of the loan officer that the database cannot place in time, and which may restate the outcome. It is also supported by an account record that appears to contain the loan itself. Without these fields, five classifiers reach an AUC of 0.80 to 0.87, and a rule with two conditions reaches 0.82. Because several fields contain the same information under different names, the removal of individual fields does not reveal the origin of the result. The database contains no refused application, no repayment date, no identifier of the credit product and no record of the scale against which amounts were set. None of this information can be recovered from the table by any method of analysis.

We have therefore treated the problem as one of specification. The paper states the records that are indispensable for each of three lending decisions and five further requirements that apply to all of them. Applied to the database from which it was derived, the specification shows that none of the three decisions is supported with certainty.

The records that the institution would need are largely in its possession. Refused files are kept at the branches, repayment incidents are recorded in visit reports, credit ceilings are set in a standing document, and requested amounts appear on every application. A specification of what to extract, and for which decision, was not available when the data were assembled. Without such a specification, a high performance figure of the kind reported here cannot be interpreted as a measure of borrower risk. This is a warning to the analysts, funders and supervisors who accept a performance figure without knowing when each field was written.

\begin{Backmatter}

\paragraph{Acknowledgments} We thank the institution and the loan officer who answered our questions, neither of whom is named, for their time and openness.

\paragraph{Use of Artificial Intelligence} In addition to the analysis code (Section~\ref{sec:repro}), the authors used Claude models to check bibliographic references against their sources and to draft and revise the manuscript and its LaTeX source. The revision of November 2026 used Claude Fable 5.1, Claude Opus 5.5 and Claude Fable 5.2, and the revision of December 2026, which reran the analysis without the judgements of the officer and then without the account turnover, used Claude Opus 5.5 and Claude Opus 5.6. All analytical decisions, interpretations of the fieldwork and the specification were made and validated by the authors, who are entirely responsible for the content of the paper.

\paragraph{Funding Statement} This work received no specific grant from any funding agency, commercial or not-for-profit sectors.

\paragraph{Competing Interests} D.N. Tatchou Nkouindja held a student placement at the institution that supplied the data. The other authors declare none.

\paragraph{Data Availability Statement} The analysis code and a synthetic dataset are openly available on Zenodo at \url{https://doi.org/10.5281/zenodo.23320630}. The synthetic data reproduce the schema, the variable types, the category frequencies and the structure of missing values of the original data. Each column is drawn independently, rare categories are pooled, and no real combination of values is retained. The identical pairs of fields described in Section~\ref{sec:identical} are restored so that the check for distinct fields can be run. On the synthetic data, discrimination falls to chance (AUC = 0.44), as intended. The underlying loan records contain personal data of identifiable borrowers, are subject to banking confidentiality, and cannot be shared.

\paragraph{Ethical Standards} Access to the records was obtained through a student placement, on the basis of an internship letter and the verbal agreement of the management of the institution. No written data sharing agreement was concluded. Borrowers did not consent to the use of their records. The analysis is retrospective and uses information collected in the ordinary course of lending. The applicant identifier was removed before analysis, the institution is not named, and only aggregate quantities are reported. The loan officer whose account is reported in Section~\ref{sec:setting} gave written informed consent to participation and to the publication of the reported passages, after reading each of them in English with a French translation.

\paragraph{Author Contributions} D.N. Tatchou Nkouindja: Conceptualisation, Data curation, Investigation, Formal analysis, Software, Visualisation, Writing -- original draft. J.L.E.K. Fendji: Conceptualisation, Supervision, Writing -- review and editing. C. Thron, and M. Atemkeng: Writing -- review and editing.

\paragraph{Supplementary Material} The supplementary material (Sections S1 to S8) is provided as an ancillary file with this preprint (supplement.pdf).

\end{Backmatter}

\end{document}